\pdfoutput=1
\documentclass[
    aps, pra,
        superscriptaddress,
        twocolumn,
	10pt,
	floatfix, 
	floatfix,nobibnotes,
        nofootinbib,
        longbibliography,
	tightenlines
]{revtex4-2}
\usepackage[final]{graphicx}
\usepackage{times,bbm,amsmath,amssymb}
\usepackage{epsfig,color}
\usepackage{xcolor}
\usepackage{hyperref}
\hypersetup{
    colorlinks = true
}
\usepackage{cleveref}
\usepackage{microtype}

\usepackage{booktabs}
\usepackage{float}
\usepackage[caption = false]{subfig}

\usepackage[greek,english]{babel}
\usepackage{thumbpdf,enumerate}
\usepackage{booktabs}
\usepackage{sidecap}
\usepackage{pst-grad,bm}
\usepackage{epigraph}
\usepackage{longtable}
\usepackage{ulem}
\usepackage{acronym}
\usepackage{physics}
\usepackage{dsfont}
\usepackage{tabularx}
\usepackage{mathtools}
\usepackage{physics}

\usepackage{easyReview}
\usepackage{hyperref}
\usepackage{comment}

\definecolor{ColorNoteDenis}{RGB}{150, 0, 255}
\definecolor{ColorModDenis}{RGB}{150, 0, 255}
\definecolor{ColorRemove}{RGB}{255, 0, 0}
\definecolor{ColorMove}{RGB}{255, 165, 0}
\definecolor{Simone}{RGB}{0, 127, 255}
\definecolor{HHFF}{RGB}{0, 128, 128}

\begin{document}

\title{Machine-learning-based characterization of programmable 3D integrated photonic processors}

\author{Simone Di Micco}
\thanks{These two authors contributed equally}
\affiliation{Dipartimento di Fisica, Sapienza Universit\`{a} di Roma, Piazzale Aldo Moro 5, I-00185 Roma, Italy}

\author{Denis Stanev}
\thanks{These two authors contributed equally}
\affiliation{Dipartimento di Fisica, Sapienza Universit\`{a} di Roma, Piazzale Aldo Moro 5, I-00185 Roma, Italy}

\author{Leopoldo Villoni}
\affiliation{Dipartimento di Fisica, Sapienza Universit\`{a} di Roma, Piazzale Aldo Moro 5, I-00185 Roma, Italy}

\author{Francesco Hoch}
\affiliation{Dipartimento di Fisica, Sapienza Universit\`{a} di Roma, Piazzale Aldo Moro 5, I-00185 Roma, Italy}

\author{Taira Giordani}
\affiliation{Dipartimento di Fisica, Sapienza Universit\`{a} di Roma, Piazzale Aldo Moro 5, I-00185 Roma, Italy}

\author{Nicol\`o Spagnolo}
\affiliation{Dipartimento di Fisica, Sapienza Universit\`{a} di Roma, Piazzale Aldo Moro 5, I-00185 Roma, Italy}

\author{Marco Gardina}
\affiliation{Ephos, Viale Decumano 34, 20157 Milano, Italy}

\author{Andrea Crespi}
\affiliation{Dipartimento di Fisica, Politecnico di Milano,
Piazza Leonardo da Vinci 32, 20133 Milano, Italy}
\affiliation{Istituto di Fotonica e Nanotecnologie,
Consiglio Nazionale delle Ricerche (IFN-CNR),
Piazza Leonardo da Vinci 32, 20133 Milano, Italy}

\author{Francesco Ceccarelli}
\affiliation{Istituto di Fotonica e Nanotecnologie,
Consiglio Nazionale delle Ricerche (IFN-CNR),
Piazza Leonardo da Vinci 32, 20133 Milano, Italy}

\author{Roberto Osellame}
\email{roberto@ephos.io}
\affiliation{Ephos, Viale Decumano 34, 20157 Milano, Italy}
\affiliation{Istituto di Fotonica e Nanotecnologie,
Consiglio Nazionale delle Ricerche (IFN-CNR),
Piazza Leonardo da Vinci 32, 20133 Milano, Italy}

\author{Fabio Sciarrino}
\email{fabio.sciarrino@uniroma1.it}
\affiliation{Dipartimento di Fisica, Sapienza Universit\`{a} di Roma, Piazzale Aldo Moro 5, I-00185 Roma, Italy}

\begin{abstract}
    Among the various platforms available for quantum computing, integrated photonics is attracting increasing attention due to its scalability, low losses, and intrinsic stability. In particular, reconfigurable continuously coupled photonic interferometers with a 3D layout, equipped with thermal controllers, provide a highly compact architecture capable of supporting a large number of waveguides, thereby significantly increasing the dimension of the accessible Hilbert space while simultaneously improving connectivity between spatial modes. Although several strategies for programming such devices have been proposed in the literature, an efficient and general solution has yet to be found, making their optimal reconfiguration an open challenge.
    We train two neural networks to predict and control the intensity response of continuously coupled three-dimensional photonic processors with 32 and 128 modes. Using classical light injected into four input modes for each interferometer, we learn the relation between heater voltages and normalised output intensities. When the voltages predicted by the model are applied to the devices, the measured distributions agree with the targets with mean Kullback–Leibler divergences of $1.1\times10^{-3}$ and $4.1\times10^{-3}$, respectively. Thus, this method proves to be an effective tool when dealing with large-scale optical processors that require complex characterisation processes.
\end{abstract}

\maketitle

\section{Introduction}

Developing controllable quantum hardware capable of executing algorithms and simulations beyond classical reach is a central objective across several physical platforms \cite{feynman_simulating_1982, DiVincenzo2000, Nielsen_Chuang_2010, Grover1997, Shor1997, Lloyd1996, Reiher2017, Montanaro2016, Preskill2018, Kim2023, acharya2025, Postler2022, Bluvstein2023, Couteau2023}. Among these, integrated photonics provides a compact, phase-stable architecture to implement multi-mode linear optical transformations \cite{Flamini2018, Wang2019, Pelucchi2021, Corrielli2021}.
Such linear optical interferometers have already supported demonstrations of quantum computational advantage \cite{makarovskiy2026} alongside a variety of quantum information applications and quantum algorithms %
\cite{Wang2019, Hasnaou_Review, malik2026highdimensionalquantumphotonicsroadmap}. As photonic processors scale up to large number of modes, accurately modelling and programming their response remains challenging for specific classes of optical circuits.

In recent years, a new promising class of optical devices has been developed, featuring a continuously coupled three-dimensional architecture \cite{Peruzzo2010QuantumWalks,Hoch2022, DiMicco2026BosonSampling128, Denis128Quantum}, in contrast to earlier architectural designs which featured a planar layout, with localised interactions among different waveguides. 
While the scheme with such localised interactions allows for a precise programming of the device, using decomposition algorithms such as those developed by Reck et al. \cite{ReckDecomp} and Clements et al. \cite{ClementsDecomp}, the continuously coupled architecture offers superior compactness and scalability, yet currently lacks an optimal strategy for programming its operation. Decomposition strategies have also been proposed for continuously coupled integrated interferometers \cite{Youssry2025}, but the significant circuit depth required by these approaches can limit their experimental implementation.
Programming these devices, typically by exploiting thermo-optic phase shifters that are controlled by tuning the electrical voltages applied to integrated thermal heaters, requires a map from the desired optical response to experimentally accessible control settings. 

Previous machine-learning approaches have used quantum measurements to program continuously coupled 3D integrated optical circuits \cite{DenisCCSimTrain,Denis128Quantum}, while tandem neural networks have been demonstrated experimentally for voltage configuration and calibration in programmable photonic circuits~\cite{MLOpticalProgram1, Fan2025Tandem,RausellCampo2026Calibration}. 
More broadly, machine learning has proven effective for programming and characterising linear optical circuits across several scenarios, including measurements with quantum and/or classical light \cite{MLOpticalProgram2, Cimini2021, Cimini2023}. To what extent continuously coupled 3D architectures can be modelled and controlled using only classical-light intensity measurements, however, remains largely unexplored.

\begin{figure}[h!]
    \centering
    \includegraphics[width=1\linewidth]{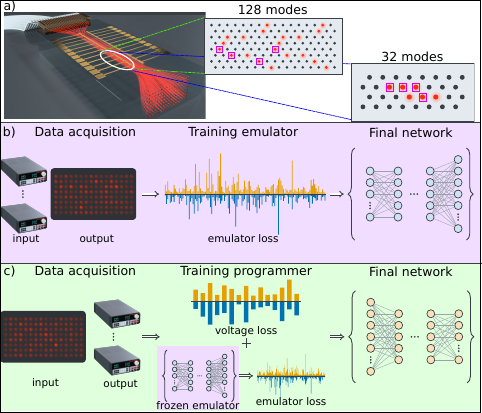}
    \caption{\textbf{Conceptual scheme of the machine-learning characterization.} 
\textbf{a)} Schematic representation of the two continuously coupled three-dimensional integrated interferometers investigated in this work, featuring 32 and 128 spatial modes, respectively. The glowing red dots indicate the accessible input modes, 20 for the 128-mode device and 6 for the 32-mode one. Among these, the dots enclosed in a square mark the input modes used in this experiment.
\textbf{b)} Training pipeline of the \emph{emulator network}: experimental datasets mapping the electrical currents applied to the thermal heaters (input) to the measured output intensity distributions (output) are used to train a neural network by minimising the emulator loss, yielding the trained model. 
\textbf{c)} Training pipeline of the \emph{programmer network}: target output intensity distributions (input) and the corresponding heater currents (output) are used to train the model. During training, the total loss function combines the direct programmer loss on the predicted voltages with the emulator loss obtained by passing the predicted voltages through the pretrained emulator with frozen weights (\emph{frozen emulator}). 
}
    \label{fig:conceptual}
\end{figure}

In this work, we provide a step forward in this direction by using %
machine-learning models to learn the relationship between heater voltages and measured output intensity distributions in continuously coupled integrated photonic devices with 32 and 128 modes. We train both an \emph{emulator network}, which takes as input the control parameters and gives the predicted output distributions, and a \emph{programmer network}, which takes the output distributions of the circuit as input, and gives the values of the voltage settings %
to reproduce said distribution. The emulator network is trained directly on the data, while for training the programmer network we used both the raw data and the trained emulator network, to achieve better training results (see Fig.~\ref{fig:conceptual}). %
The employed method follows a black-box approach, meaning that we do not need to have an a priori characterisation of the behaviour of the integrated optical circuit for this method to work. This also means that this method can be applied to different interferometric architectures, without the need to significantly alter its working principles.

Because we probe one input at a time rather than interfering coherent superpositions of inputs~\cite{RahimiKeshari2013Direct, Hoch2023}, our measurements do not determine the optical phases and therefore do not provide a complete characterisation of the implemented unitary. 
Nonetheless, this limitation does not affect some classical optical computing protocols, for which controlling the output intensity distributions is already sufficient \cite{Shastri2021,McMahon2023}. Quantum protocols, by contrast, rely on multi-photon interference and thus require a complete characterisation and control of the transfer matrix. In such a regime, the partial characterisation analyzed in this manuscript can nevertheless be used as a good starting point for further optimisations via quantum-based protocols \cite{DenisCCSimTrain}, thereby complementing existing tools thus enabling the use of these large-scale integrated interferometers for quantum computing applications.

In Section \ref{sec:ChipStructure} we give an overview of the experimental setup used for this work. Then, in Section \ref{sec:NNStructure} we describe the structure of the neural networks trained, as well as the chosen loss functions. After that, in Section \ref{sec:Results} we report the results for the various trained models. Finally, in Section \ref{sec:Conclusion} we provide some final remarks on the overall results, and discuss the current limitations of the approach, as well as possible future developments.

\section{Experimental Setup}
\label{sec:ChipStructure}

\subsection{Continuously coupled integrated devices}
\textbf{Inner structure.} In this work, we use two reconfigurable, continuously coupled 3D photonic processors, both fabricated in borosilicate glass using the femtosecond laser writing technique \cite{Corrielli2021}. The first device features 32 modes and is optimised for horizontally polarised light at 785~nm, while the second features 128 modes and operates with horizontally polarised light at 927~nm. In the central region of both devices, the waveguides are arranged in a triangular lattice, where continuous coupling between neighbouring waveguides takes place.

\textbf{Reconfigurability.} Reconfigurability is provided by resistors deposited on the top surface of each device: the 32-mode processor is equipped with 18 resistors, and the 128-mode one with 24. In both cases, the resistors are arranged symmetrically with respect to the longitudinal axis of the device (i.e., the axis parallel to the propagation direction), with nine resistors on each side for the 32-mode processor and twelve for the 128-mode one, so that they are grouped into facing pairs (see Fig.~\ref{fig:conceptual}a). Applying a voltage to a resistor dissipates heat through the Joule effect. This locally modifies the refractive index of the substrate, thereby changing the propagation constants of the waveguides and, consequently, the unitary transformation implemented by the processor. For both chips, a maximum voltage of 8~V can be applied to each resistor. However, in the 32-mode device, significant thermal cross-talk is observed between facing resistors; therefore, when two facing resistors are activated simultaneously, the voltage applied to each of them is limited to 5~V to avoid damaging the device. This restriction does not apply to the 128-mode processor, where the cross-talk between facing resistors is weaker, and facing resistors can be activated simultaneously at any voltage within the 8~V limit. In these continuously coupled interferometers, the heat dissipated in each resistor affects all the waveguides in the array given their arrangement in a tight cluster.

\textbf{Input/Output coupling.} Fan-in and fan-out regions connect the triangular lattice of the central region to a square lattice at the device facets. At the input facet, single-mode fibres are pigtailed to the fan-in region; six input modes are accessible in the 32-mode processor and 20 in the 128-mode one. At the output facet, the waveguides are arranged in a square lattice of four rows and eight columns for the 32-mode processor, and of eight rows and sixteen columns for the 128-mode one. In both devices, no fibres are attached to the output facet, so that the output light propagates directly in free space.

\subsection{Setup}
\begin{figure*}[ht]
    \centering
    \includegraphics[width=0.9\linewidth]{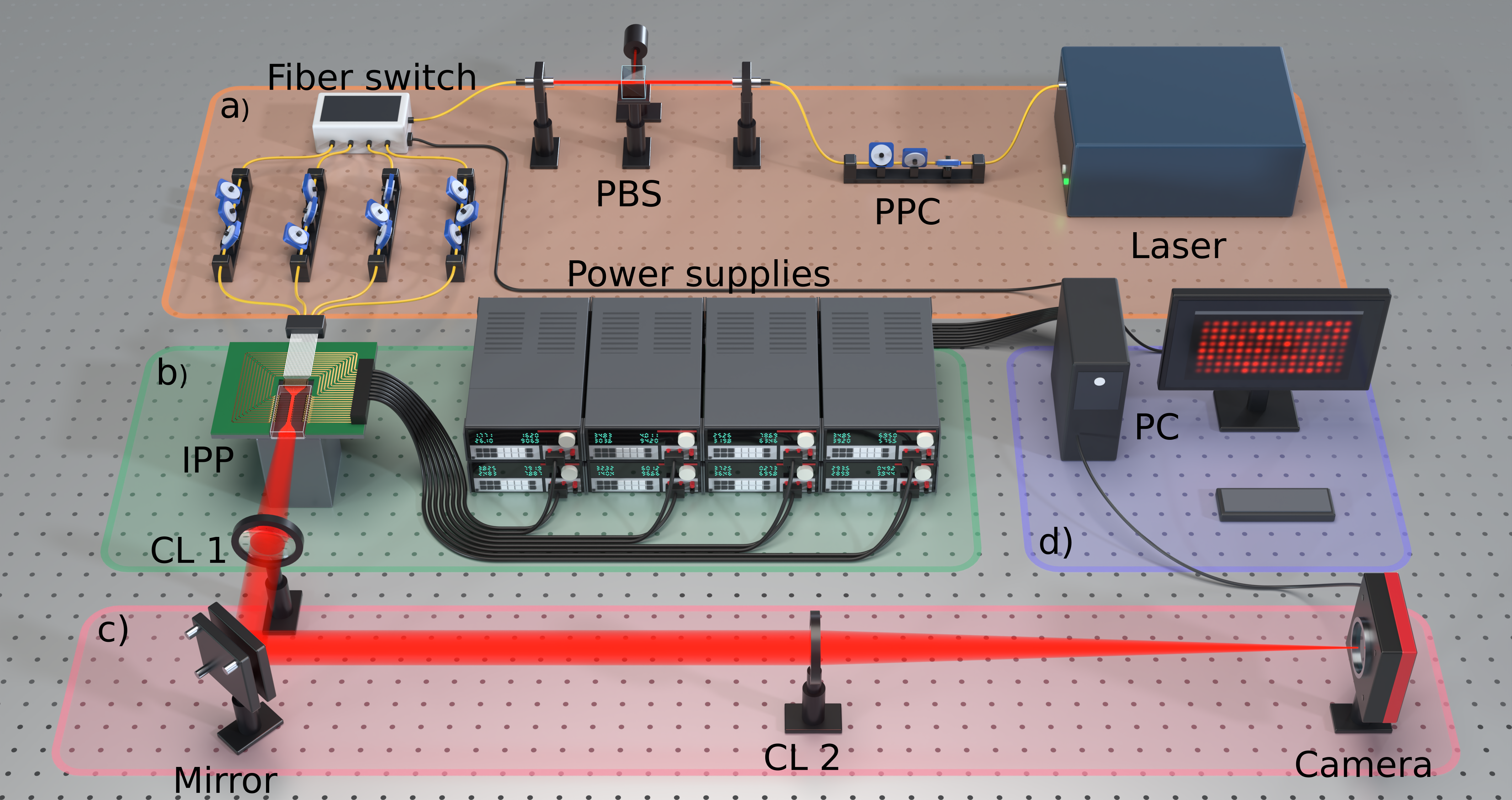}
    \caption{\textbf{Experimental setup for automated data acquisition and thermo-optic control.} 
\textbf{a)} Input preparation and routing stage: coherent light from a laser passes through a paddle polarisation controller (PPC) and a free-space polarising beam splitter (PBS) to fix the input polarisation, before entering a $1\times 4$ optical fibre switch. Each of the four output fibres passes through an additional PPC and is coupled to a distinct input waveguide of the device. 
\textbf{b)} Reconfigurable integrated optical circuit and control electronics: the continuously coupled integrated photonic processor (IPP) is interfaced with multi-channel power supplies that independently tune the electrical currents driving the integrated thermal heaters. 
\textbf{c)} Output imaging stage: the light emerging from the output facet is collected and imaged onto a camera by means of two convex lenses (CL~1 and CL~2) and a steering mirror.
\textbf{d)} Automated control unit: a personal computer (PC) selects the input mode by controlling the fibre switch, manages the heater current settings applied by the power supplies, and acquires the output intensity distributions recorded by the camera.}

    \label{fig:setup}
\end{figure*}

The fibre-coupled laser is sent through a polarising beam splitter, and only the transmitted component is collected, ensuring a well-defined linear polarisation. The light is then routed to a four-channel fibre switch, whose outputs are connected to four of the accessible input modes of the device. Before reaching the processor, each input fibre passes through a set of polarization-controller paddles, which allows the input polarisation to be adjusted independently in each arm. Light is thus injected into one input mode at a time and propagates through the device. The reconfiguration of the 32-mode processor is performed, in this experiment, using up to 5 resistors, while for the 128-mode one using up to 15 resistors. %
At the output of each device, a first convex lens collimates the output light, and a second convex lens images the output facet onto a camera, which is used to measure the intensities of all output modes. A schematic of the apparatus is shown in Fig.~\ref{fig:setup}.

\section{Neural Network Structure}
\label{sec:NNStructure}

For this work, we trained two neural networks. The first one is an emulator network, that aims to replicate the behaviour of the integrated processor, taking as input the voltages applied to the resistances, and producing as output the normalized intensity distributions. The second one is a programmer network, which takes as input the normalized intensity distributions from the interferometer, and gives as output a prediction of the voltages used to generate these distributions. Both models were trained using the Python library Pytorch \cite{PytorchPaper}, and part of the optimisation of the hyperparameters was done using the Optuna library \cite{OptunaPaper}. For the datasets used, the split was 80-10-10, as 80\% of the dataset was used for training, 10\% for validation, and 10\% for test. 
Both the emulator and programmer models are implemented as fully connected feed-forward neural networks, also known as Multilayer Perceptrons (MLP) \cite{MLPPaper1, MLPPaper2}. 
For optimising the models, we used the AdamW optimiser \cite{AdamWPaper}, and we made use of dropout \cite{DropoutPaper} to minimise the risk of overfitting and increase the stability of the training.

The emulator model takes the control voltages as input and returns the predicted output distributions in the form of an $N \times M$ matrix, where $N$ is the number of input modes, and $M$ is the number of output modes. A row-wise softmax is then applied to obtain $N$ independent probability distributions. 
Instead of feeding the voltages directly to the input of the network, we instead chose to use the squares of the voltages $V_i^2$, as that gives a behaviour that is closer to being linear with respect to the propagation constants. That is because the shift of the propagation constants depends on the shift in temperature, which depends on of the dissipated power in the resistors. If we then assume that the value of the resistance is fixed, the dissipated power depends on the square of the voltage applied, which leads to ${\Delta a_{prop} \propto \Delta T \propto P \propto V^2} $ . While this is a simplified model, previous experimental measurements showed that it provides a good description of the system response \cite{Denis128Quantum}.
Before being supplied to the emulator, the squared control voltages are rescaled to the $[0,1]$ range. 

For the emulator model, the training loss is a hybrid built from three terms:
\begin{equation}
\mathcal{L}_{\mathrm{emulator}} = \mathcal{L}_{\mathrm{CE}} + \alpha \mathcal{L}_{\mathrm{MSE}} + \beta \mathcal{L}_{\mathrm{MAE}} ,
\end{equation}
where the cross-entropy (CE) term is
\begin{equation}
\mathcal{L}_{\mathrm{CE}}^{(c)} = - \sum_{j=1}^{M} p_{c,j} \log q_{c,j} ,
\end{equation}
for each input mode $c \in \{1,\dots,N\}$, where $M$ is the number of output modes, $N$ is the number of input channels used, and $p_{c,j}$ and $q_{c,j}$ are respectively the target and predicted output distributions. The total cross-entropy is then the average over the N inputs:
\begin{equation}
\mathcal{L}_{\mathrm{CE}} = \frac{1}{N}\sum_{c=1}^{N}\mathcal{L}_{\mathrm{CE}}^{(c)} .
\end{equation}

The Mean Squared Error (MSE) and Mean Absolute Error (MAE) terms are defined as follows:
\begin{align}
\mathcal{L}_{\mathrm{MSE}} = \frac{1}{N \cdot M} \sum_{c=1}^{N}\sum_{j=1}^{M} \left( q_{c,j} - p_{c,j} \right)^2 ,  \\
\mathcal{L}_{\mathrm{MAE}} = \frac{1}{N \cdot M} \sum_{c=1}^{N}\sum_{j=1}^{M} \left| q_{c,j} - p_{c,j} \right| .
\end{align}

The cross-entropy term is the main term and drives the probabilistic reconstruction, while the MSE and MAE improve the point-wise agreement between the predicted and target distributions. 

The programmer takes the flattened target intensity distributions as input and proposes a voltage vector. Because different voltage settings may produce similar measured responses, the recorded voltage vector serves as a training reference rather than as the unique solution.
A sigmoid activation bounds each voltage output individually.
For its loss, we use a combination of a loss in the voltage space and a probability-space consistency term evaluated through the frozen emulator model chosen previously. 
For the loss in the voltage space we use the Huber loss \cite{HuberLoss}
\begin{equation}
\mathcal{L}_{\mathrm{volt}} = \frac{1}{R} \sum_{i=1}^{R} \phi_{\gamma}\!\left( \hat{V}_i - V_i \right),
\end{equation}
with
\begin{equation}
\phi_{\gamma}(x) =
\begin{cases}
\frac{1}{2} x^2, & |x| \le \gamma, \\
\gamma \left( |x| - \frac{1}{2}\gamma \right), & |x| > \gamma,
\end{cases}
\end{equation}
where $\hat{V}$ is the voltage vector predicted by the model, $V$ is the target voltage vector, and $R$ is the number of controllable resistances. This loss behaves quadratically for small errors and linearly for large ones, so it is less sensitive to large voltage mismatches than a pure MSE loss. 

To enforce consistency in intensity space, we pass the predicted voltage vector through the frozen emulator $F$. Let $p$ denote the target output distributions and define
\begin{equation}
q = F(\hat{V}) 
\end{equation}
as the distribution reconstructed by feeding the predicted voltages through the emulator model.
As emulator loss $\mathcal{L}_{\mathrm{prob}}$ we use the cross-entropy $\mathcal{L}_{\mathrm{CE}}$ between the target and reconstructed distributions, averaged over the $N$ rows. 
The MSE and MAE terms were not used here to avoid increasing both the number of hyperparameters to be optimized and the computational cost.
The total programmer loss is therefore
\begin{equation}
\mathcal{L}_{\mathrm{programmer}} = \mathcal{L}_{\mathrm{volt}} + \lambda_P \mathcal{L}_{\mathrm{prob}} ,
\end{equation}
where $\lambda_P$ is a hyperparameter that can be tweaked to balance the contributions of the two losses to the overall programmer loss. This formulation constrains the programmer model not only to predict voltages close to the reference ones, but also to produce voltages that generate the desired output distribution, thus increasing the stability of the trained model. 

\section{Results}
\label{sec:Results}

\begin{figure*}[ht!]
    \centering
    \includegraphics[width=1\textwidth]{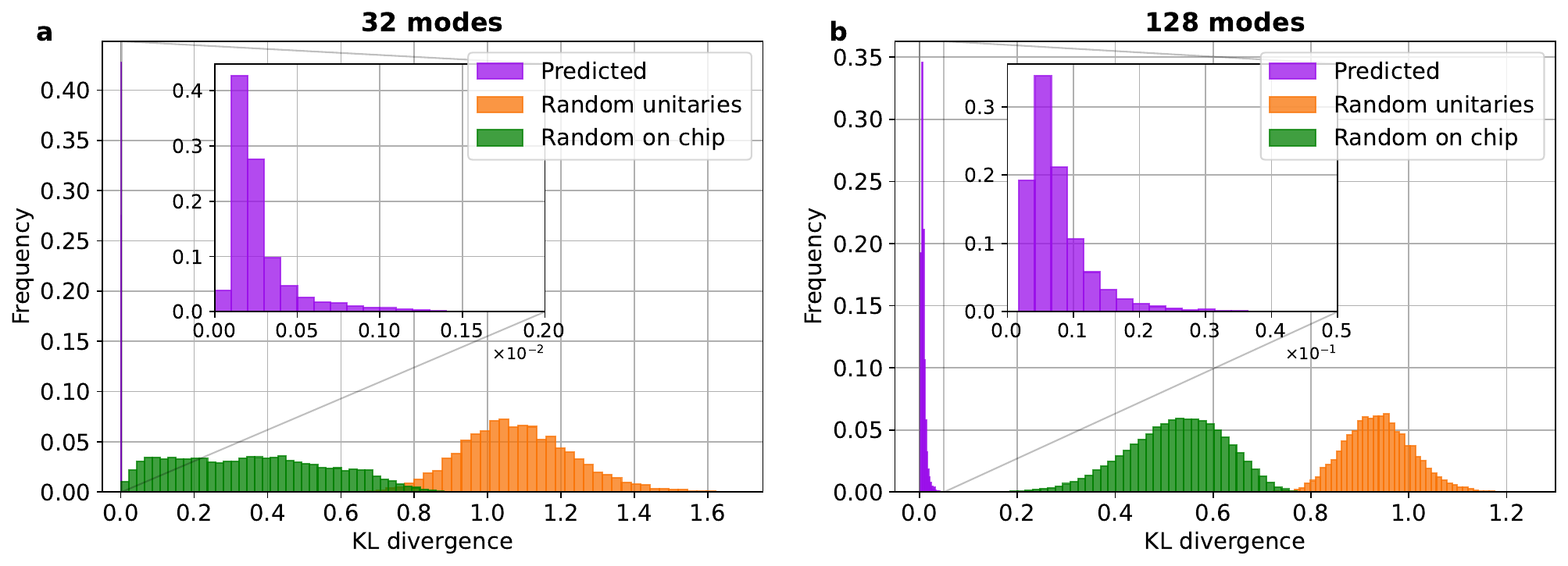}
    \caption{\textbf{Results of emulator models.} Comparison of the KL divergence obtained when comparing the target distributions with: the distribution predicted by the emulator model (Predicted), the output intensity distributions calculated from a Haar-random unitary of the same dimension (Random unitaries), and the output intensity distributions measured with a randomly selected heater configuration (Random on chip). a) Results for the 32 mode processor. b) Results for the 128 mode one.}
    \label{fig:MetricsEmulator}
\end{figure*}

In this section, we will first show the results of the emulator model, and then those of the programmer model, providing a hardware validation. In all these cases, we report the results both for the 32 mode and the 128 mode processors. 

For evaluating the performance of the trained networks, we use the Kullback–Leibler (KL) divergence \cite{KLDivPaper} between the target and predicted distributions, averaged over the $N$ input modes used:
\begin{equation}
D_{\text{KL}} = \frac{1}{N}\sum_{c=1}^{N}\sum_{j=1}^{M} p_{c,j} \log \frac{p_{c,j}}{q_{c,j}} .
\end{equation}
To contextualise these values, we also compare each target intensity distribution with two references: the output intensities calculated from a Haar-random unitary of the same dimension (``random unitaries''), and the output intensities measured with a randomly selected heater configuration on the same interferometer (``random on chip''). 
Before discussing the results of the trained models, it is also worth noting the stability of the devices. To evaluate that, we made repeated measurements with the same voltage settings, and compared the resulting output distributions. The KL divergence between repeated acquisitions at fixed voltages quantifies measurement repeatability and provides a reference for interpreting the model errors. For the 32 mode processor, the average of the KL divergence from comparing the distributions of these repeated measurements is $D^{(32)}_{\text{KL}} = (4.4 \pm 4.9) \times 10^{-4} $, while for the 128 mode one it is $D^{(128)}_{\text{KL}} = (1.0 \pm 0.9) \times 10^{-3} $.

For the emulator model, calculating the KL divergence of the probability distributions is a straightforward process, as we just compute it using the target and predicted distributions. For the programmer models, we instead have to first generate the predicted parameters from the target distributions, and then use those predicted parameters on the integrated photonic processor (IPP) to obtain the corresponding distributions. We then compare the probability distributions obtained this way to the target ones. The evaluation pipeline for the programmer model thus is:

\begin{equation}
    p_{c,j} \xrightarrow{\text{programmer model}} \hat{V}_i \xrightarrow{\text{IPP}} q_{c,j}^{\mathrm{IPP}} .
\end{equation} 

The performance of the trained emulator models for the 32 and 128 mode processors is reported in Fig.~\ref{fig:MetricsEmulator} and in Tab.~\ref{tab:MetricsEmulator}. In both cases, the neural network was trained using 100\,000 data samples, which required around 2 days of measurement time on the 32 mode processor, and around 3 days on the 128 mode one. For the 32 mode device, we used an MLP with 4 hidden layers, while for the 128 mode one we used an MLP with 6 hidden layers. The training time for the model for the 32 mode processor was around 10 minutes, while for the 128 mode one it was around 30 minutes. We did not optimise the process to minimise training time, but only to maximise the quality of the trained result, since the training time was negligible when compared to the measurement time. We report additional details on the structure and training of the networks in App.~\ref{app:TrainingDetails}.
We can see that in both cases the model is capable of predicting the correct output distribution within a small margin of error. From the intensity distributions measured at randomly selected heater configurations, we can see that the 32 mode processor has a significantly lower reprogrammability than the 128 mode one. However, the model trained on the latter device is still able to perform well, even with its higher number of modes and greater reconfigurability. In both cases, we can also see that the predicted results show an average KL divergence that is less than one order of magnitude higher than that of the baseline stability measurements, thus further indicating that the training was successful. In App.~\ref{sec:Restricted128} we show how the performance of an emulator network trained on the 128 mode processor changes when we restrict the reconfigurability of the device to be closer to that of the 32 mode one, by limiting the number of heaters used.

\begin{table}[h!]
\begin{center}
\begin{tabular}{|c | c | c | } 
 \hline
 Processor & 32 mode & 128 mode  \\
 \hline
 Predicted &  $(0.8 \pm 3.7) \times 10^{-3}$  & $(7.7 \pm 5.2) \times 10^{-3}$ \\
 \hline
 Random unitaries & $ 1.08 \pm 0.15 $  & $ 0.94 \pm 0.07 $    \\
 \hline
 Random on chip &  $ 0.36  \pm 0.21 $ & $ 0.52  \pm 0.10 $  \\
 \hline
\end{tabular}
\caption{\textbf{Summary table of the performance of the emulator models}. The table reports the average values of KL divergence for both the 32 and 128 mode processors, obtained by comparing the target distributions with: the distribution predicted by the emulator model (Predicted), the output intensity distributions calculated from a Haar-random unitary of the same dimension (Random unitaries), and the output intensity distributions measured with a randomly selected heater configuration (Random on chip). The uncertainties are given by the root mean square deviation from the average.}
\label{tab:MetricsEmulator}
\end{center}
\end{table}

For the programmer models, as stated previously, the values of KL divergence that we are using to evaluate their performance are obtained by first taking a target distribution, then obtaining the predicted parameters from the target distributions using the trained programmer model, and then using those predicted parameters on the optical processor to obtain the corresponding output distributions. It is important to note that the datasets used for training the emulator model and the programmer model are distinct. While the same dataset could be used for both, we preferred using two distinct dataset to minimize the risk that both models become too dependent on the same dataset, which could lead to worse results on unseen data. For hardware validation, we used a separate set of target intensity distributions previously measured on each chip and excluded from both training datasets. For each target, we applied the voltages predicted by the programmer and measured the resulting output distributions. This test assesses whether the programmer can reproduce experimentally accessible responses not seen during training. 

\begin{figure*}[ht!]
    \centering
    \includegraphics[width=1\textwidth]{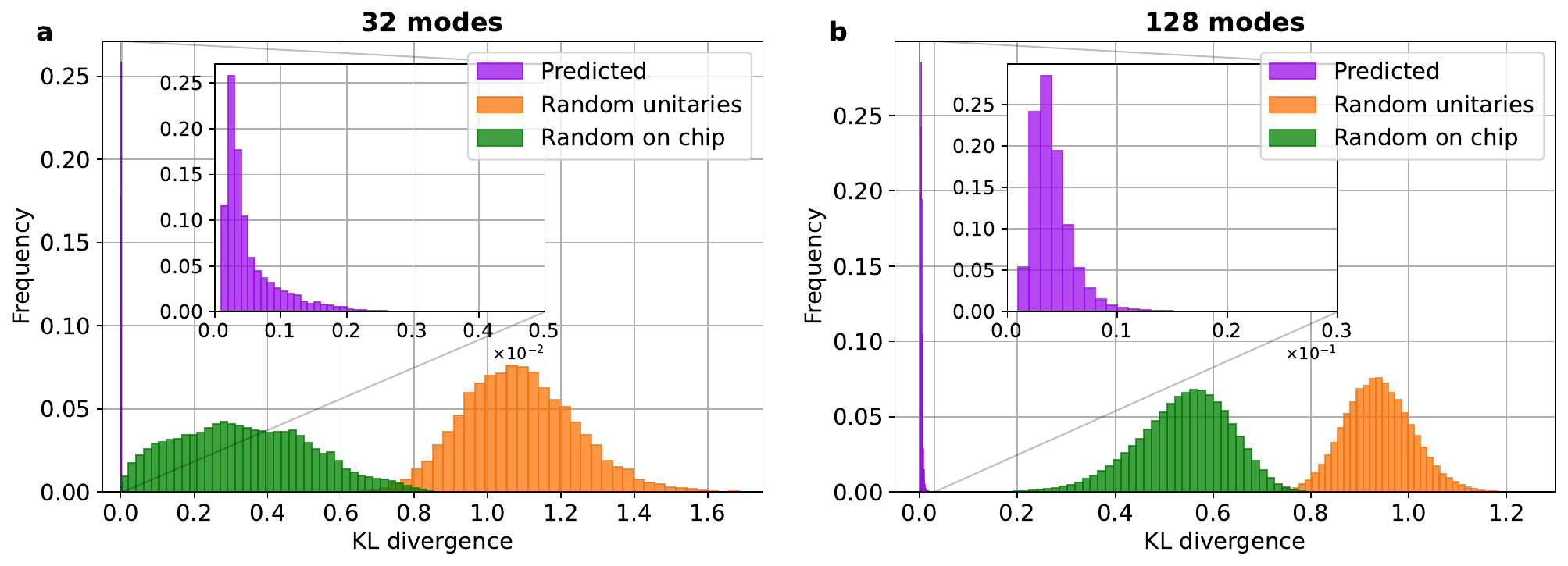}
    \caption{\textbf{Hardware validation of programmer models.} Comparison of the KL divergence obtained when comparing the target distributions with: the distribution obtained by using the parameters predicted by the programmer model on the processor, and obtaining the corresponding output distribution (Predicted), the output intensity distributions calculated from a Haar-random unitary of the same dimension (Random unitaries), and the output intensity distributions measured with a randomly selected heater configuration (Random on chip). a) Results for the 32 mode processor. b) Results for the 128 mode one.}
    \label{fig:MetricsProgrammer}
\end{figure*}

In Fig.~\ref{fig:MetricsProgrammer} and in Tab.~\ref{tab:MetricsProgrammer} we report the performance of the trained programmer models for the 32 and 128 mode processors. In both cases, the neural network was trained using 100\,000 data samples. For the size of the neural networks used, for both devices we used MLPs with the same number of hidden layer as their emulator counterpart. We can see that in both cases the model is able to predict parameters that lead to output distributions that are very close to the target ones, thus showing how this method can be used to be able to effectively program this kind of photonic devices to obtain a desired transformation.

\begin{table}[h!]
\begin{center}
\begin{tabular}{|c | c | c | } 
 \hline
 Processor & 32 mode & 128 mode  \\
 \hline
 Predicted &   $(1.1 \pm 4.8) \times 10^{-3}$  & $ (4.1 \pm 2.1) \times 10^{-3} $ \\
 \hline
 Random unitaries & $ 1.08 \pm 0.15 $  & $ 0.94 \pm 0.07 $   \\
 \hline
 Random on chip &  $ 0.34 \pm 0.18 $ & $ 0.54 \pm 0.09 $  \\
 \hline
\end{tabular}
\caption{\textbf{Summary table of the performance of the programmer models}. The table reports the average values of KL divergence for both the 32 and 128 mode processors, obtained by comparing the target distributions with: the distribution obtained by using the parameters predicted by the programmer model on the chip and obtaining the corresponding output distribution (Predicted), the output intensity distributions calculated from a Haar-random unitary of the same dimension (Random unitaries), and the output intensity distributions measured with a randomly selected heater configuration (Random on chip). The uncertainties are given by the root mean square deviation from the average. The small difference in the ``Random on chip" results when compared to those shown in Tab.~\ref{tab:MetricsEmulator} is due to the sampling being done from a different set of measurements, as the datasets used for the emulator and programmer models are distinct.}
\label{tab:MetricsProgrammer}
\end{center}
\end{table}

For the 32-mode processor, the main factor limiting the performance of the trained model is the stability of the device, as we can see by the value of the standard deviation of the KL distribution of the predicted distributions being relatively high when compared to the mean value. Repeated measurements at fixed voltages provide a reference for the variability of the measured intensity response. The KL divergence varies substantially across test examples, but its spread alone does not establish how much of the prediction error is attributable to drift. Issues with the long-term stability also limit the size of the dataset that can be used for training, as a bigger dataset would require longer measurement time, which would therefore be more affected by the long-term stability of the device. 

On the other hand, for the 128 mode processor the main factor limiting the performance of the trained model is the size of the used dataset. Indeed, for the emulator model we have made several tests with different dataset sizes, and saw that the mean KL divergence went from $7.7\times10^{-3}$ with $100\,000$ samples to $6.1\times10^{-3}$ with $200\,000$ samples, using the same network size.
The larger dataset yielded a lower mean divergence in this comparison. The main-text benchmarks use datasets of 100\,000 samples, as that was deemed as the best compromise between measurement time needed to collect the dataset and quality of the results of the trained networks. The 200\,000-sample dataset is used in the separate dataset-size study for the 128-mode emulator, which we report in App. \ref{app:DatasetSize}, where we study how the size of the dataset affects the training of the models.

Overall, for all the reported configurations we can say that the trained models performed adequately, while still showing some small room for improvement. Indeed, we can see that the predicted results show an average KL divergence that is significantly lower than that of the random sampling. In fact, the KL divergence of the predicted results is less than one order of magnitude higher than that of the baseline stability measurements, which provide a benchmark for measurement repeatability, thus further indicating that the training was successful.

\section{Conclusion}
\label{sec:Conclusion}

In this work we developed a pipeline to efficiently train neural network models that, after being trained on data from a specific interferometer, could learn the relationship between the tunable parameters and the performed transformation for continuously coupled optical processors. The inverse model proposes heater settings for target output intensity distributions on the four probed inputs. Applying these settings to the chip validates intensity-based programming, but does not establish that the device implements a prescribed unitary. This method adopts a black-box approach, thus not requiring an a priori characterisation, and in general being applicable to a wide range of optical devices. The method was tested experimentally on 2 different experimental setups, a 32 mode optical processor, with 5 tunable parameters, and a 128 mode optical one, with 15 tunable parameters. Both employed devices are continuously coupled optical interferometers featuring a 3D architecture, which lack a general analytical recipe to translate a desired unitary into experimentally accessible heater settings. 

The models trained for both processors have provided satisfactory results, showing how this method can be successfully applied to obtain a very good approximation of the correlation between the tunable parameters of the chip and the implemented unitary transformation, which is useful in scenarios where an analytical approach is not feasible, such as the ones we considered. Our results have shown that this method can be successfully trained with a limited number of measurements, as well as highlighted the factors that can limit its overall performance.

While this method proved to be effective even when significantly increasing the number of optical modes, further work is needed to study how well it scales on interferometers with a significantly higher number of tunable parameters, and which are capable of a wider range of unitary transformations. In addition, a key open problem for continuously coupled 3D architectures is characterising the space of reachable unitary matrices, or achievable output intensity distributions, given a limited set of control parameters relative to the circuit size. The data-driven emulation and inverse-programming framework introduced in this work will be instrumental in addressing this question. Finally, the method does not currently take into account the phases of the implemented unitary transformation, which is not usually an issue when dealing with just classical light sources, but limits its applicability when dealing with photonic quantum states; in those cases, while it cannot provide a full characterisation, it can still serve as a solid starting point for further optimisations via quantum-based protocols. Thus, these results open new possibilities for large-scale integrated devices that are difficult to characterise, offering a powerful tool to model and program their response.

\begin{acknowledgments}
This work is supported by the European Union via project QLASS (“Quantum Glass-based Photonic Integrated Circuits” - Grant Agreement No. 101135876), by PNRIC ‘Q-SUD’ (1\_16868501004\_0001741), Action 1.1.2 ‘Q-SUD’ (1741\_QIIR112\_00051) and by FARE Ricerca in Italia QU-DICE (Grant n. R20TRHTSPA).\\
The authors used Claude Code (Anthropic, Claude Opus 5.5) to assist in writing the software for data acquisition, analysis, and figure generation; all code was reviewed and validated by the authors, who take full responsibility for the results
\end{acknowledgments}

\appendix

\section{Details on the structure and training of the neural networks}
\label{app:TrainingDetails}

\begin{figure}[h!]
    \centering
    \includegraphics[width=1\linewidth]{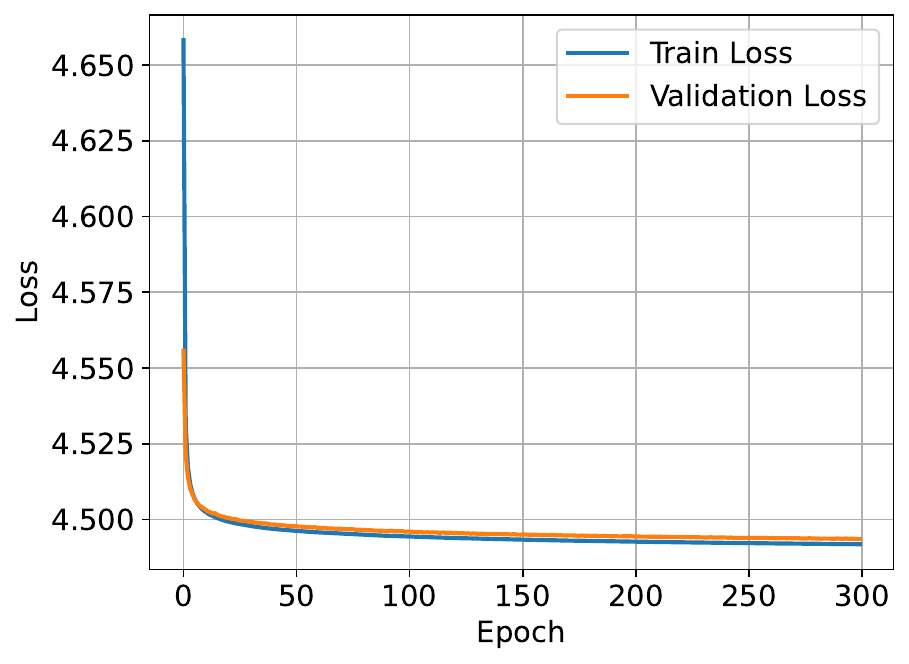}
    \caption{\textbf{Behaviour of the loss during the training of the 128 mode emulator network.} We report the training and validation loss for the training of the 128 mode emulator network.}
    \label{fig:TrainingLoss}
\end{figure}

Here we report the hyperparameters used for the networks structure and training. We also show the behaviour of the loss during one of the trainings of the 128 mode emulator network in Fig. \ref{fig:TrainingLoss}.

For constructing the dataset, we sampled randomly from the interferometer, using a random uniform sampling in the space of the accessible squared voltages. The squared voltage range used was [0, 60] $V^2$, which was then rescaled to the [0, 1] range before being given to the network. 

For the emulator network for the 32 mode integrated device we used 4 hidden layers, with sizes [395, 54, 151, 743]. For the activation function used between hidden layers we used the GELU activation function \cite{GELUPaper}. We used a learning rate of 0.001 with a weight decay of 0.00003, a dropout probability of 0.0002, a batch size of 64, and trained for 80 epochs. For the hyperparameters of the loss, we used $\alpha = 1.36$ and $\beta = 0.79$.

For the programmer network for the 32 mode integrated device we used 4 hidden layers, with sizes [896, 512, 464, 700]. For the activation function used between hidden layers we used the LeakyReLU activation function \cite{LeakyReluPaper}. We used a learning rate of 0.001 with a weight decay of 0.00003, a dropout probability of 0.008, a batch size of 64, and trained for 80 epochs. For the hyperparameters of the loss, we used $\gamma = 0.005$ and $\lambda_P = 0.001$.

For the emulator network for the 128 mode integrated device we used 6 hidden layers, with sizes [400, 300, 400, 800, 1600, 2400]. For the activation function used between hidden layers we used the GELU activation function. We used a learning rate of 0.001 with a weight decay of 0.0003, a dropout probability of 0.0002, a batch size of 256, and trained for 300 epochs. For the hyperparameters of the loss, we used $\alpha = 10$ and $\beta = 1$.

For the programmer network for the 128 mode integrated device we used 6 hidden layers, with sizes [2400, 1600, 800, 400, 300, 400]. For the activation function used between hidden layers we used the LeakyReLU activation function. We used a learning rate of 0.001 with a weight decay of 0.0003, a dropout probability of 0.008, a batch size of 256, and trained for 300 epochs. For the hyperparameters of the loss, we used $\gamma = 0.005$ and $\lambda_P = 0.001$.

As mentioned in the main text, we did not optimise the process to minimise training time, but only to maximise the quality of the trained result, since the training time was negligible when compared to the measurement time. As such, the reported network size and training time serve only as an upper bound for what is needed to obtained the reported results, and comparable results could likely be obtained with smaller networks and a shorter training time.

Further tweaking of the hyperparameters is not likely to cause a significant increase in the quality of the trained results. This can be expected according to the following two main considerations. The first motivation is due to the closeness of the trained results to the baseline stability measurements, which provide a benchmark for measurement repeatability, thus indicating that there is little room for improvement left before hitting an experimental limit beyond which we cannot reliably detect an improvement in the results. The second consideration is that the main factors limiting the performance of the networks seem to be mostly independent on the structure or training of the network. Indeed, for the 32 mode case the main limiting factor seems to be the stability of the device, while for the 128 mode case the main limiting factor seems to be the dataset size.

\section{Training of the 128 mode processor with restricted reprogrammability}
\label{sec:Restricted128}

\begin{figure}[h!]
    \centering
    \includegraphics[width=1\linewidth]{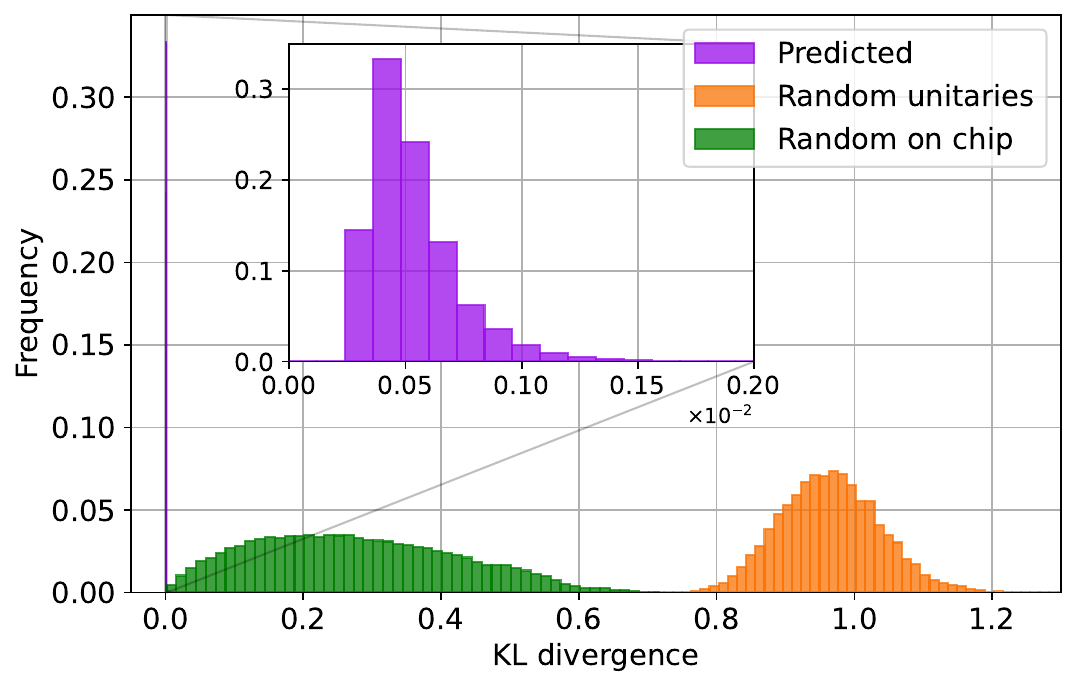}
    \caption{\textbf{Results of the emulator model for the 128 mode processor with restricted reprogrammability.} Comparison of the KL divergence obtained when comparing the target distributions with: the distribution predicted by the emulator model (Predicted), the output intensity distributions calculated from a Haar-random unitary of the same dimension (Random unitaries), and the output intensity distributions measured with a randomly selected heater configuration (Random on chip). This figure can be compared with Fig. \ref{fig:MetricsEmulator} to see how the different amount of reprogrammability affects the results.}
    \label{fig:MetricsRestricted}
\end{figure}

To be able to better compare the performance of the models trained for the two devices, minimising the impact that the reprogrammability of the chip has on the results, we also trained a different emulator model, using a dataset of the 128 mode processor where only a subset of the available heaters were used. In fact, for this dataset of the 128 mode processor we used the same number of heaters as those used for the datasets of the 32 mode one, to mimic as much as possible the reprogrammability of the 32 mode device on the 128 mode one. We report the results in Fig.~\ref{fig:MetricsRestricted}.

We find that the KL divergence of the target distributions with the predicted distributions is $ (5.7 \pm 4.6) \times 10^{-4}$, while the KL divergence of the intensity distributions measured at randomly selected heater configurations is $0.27\pm0.14$. These results can be compared with those reported in the main text in Tab.~\ref{tab:MetricsEmulator}, and show that when having the same number of trainable parameters, the model trained on the 128 mode processor is actually capable of performing slightly better. While further studies would need to be performed to ascertain the cause of this improved performance from the 32 mode processor to the 128 mode one, we consider it very likely that the main cause is the stability of the devices. On the 128 mode device, the mean KL divergence of the emulator decreases from $7.7\times10^{-3}$ in the broader control configuration to $5.7\times10^{-4}$ when the active heater set is restricted. The number of optical modes is unchanged, but restricting the heaters also changes the range of sampled intensity responses. The comparison therefore does not isolate the effect of heater count alone.

\section{Impact of the size of the dataset on the training}
\label{app:DatasetSize}

\begin{figure}[h!]
    \centering
    \includegraphics[width=1\linewidth]{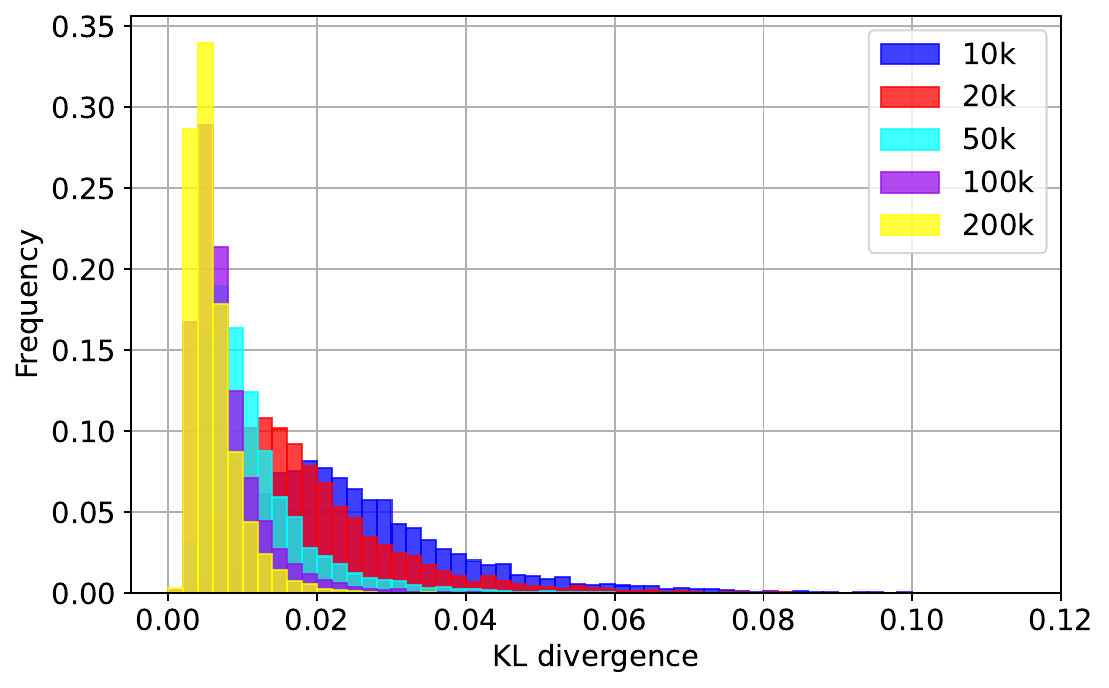}
    \caption{\textbf{Results of the emulator models for the 128 mode chip with different dataset sizes.} The KL divergence is evaluated between the measured target intensity distributions and the distributions predicted by the emulator for the same voltage settings. This comparison is done for networks trained with datasets of different sizes, ranging from 10\,000 samples to 200\,000 samples. The model trained on 100k samples is the same one as the one reported in Fig.~\ref{fig:MetricsEmulator}, and referenced in the main text.}
    \label{fig:MetricsEmulatorDifferentDatasets}
\end{figure}

To evaluate how the size of the dataset affected the training, for the 128 mode processor we trained multiple models with datasets of different sizes, ranging from 10\,000 samples to 200\,000 samples. In Fig.~\ref{fig:MetricsEmulatorDifferentDatasets} and Tab.~\ref{tab:MetricsEmulatorDifferentDatasets} we report the results.

\begin{table}[h!]
\begin{center}
\begin{tabular}{|c | c | c | } 
 \hline
 Dataset size & $D_{\text{KL}}$   \\
 \hline
 10k &   $(27 \pm 15) \times 10^{-3}$   \\
 \hline
 20k &   $(20 \pm 12) \times 10^{-3}$   \\
 \hline
 50k &   $(11.6 \pm 8.6) \times 10^{-3}$   \\
 \hline
 100k &   $(7.7 \pm 5.2) \times 10^{-3}$   \\
 \hline
 200k &   $(6.1 \pm 3.6) \times 10^{-3}$   \\
 \hline
\end{tabular}
\caption{\textbf{Summary table of the performance of the emulator models for the 128 mode processor with different dataset sizes}. The KL divergence is evaluated between the measured target intensity distributions and the distributions predicted by the emulator for the same voltage settings. This comparison is done for networks trained with datasets of different sizes, ranging from 10\,000 sample to 200\,000 samples. The model trained on 100k samples is the same one as the one reported in Tab. \ref{tab:MetricsEmulator}, and referenced in the main text.}
\label{tab:MetricsEmulatorDifferentDatasets}
\end{center}
\end{table}

We observe that the dataset size impacts the results of the trained models, with the models improving as the size of the dataset used increases. However, we also observe that this increase in performance does hit a point of diminishing returns as the dataset increases in size. As such, to achieve a good balance between the performance of the trained model and the dataset size, which influences the measurement time needed to prepare the dataset for the training, we chose to use 100\,000 samples for all the trainings reported in the main text, as our data shows that is around the point where increasing the dataset starts to yield diminishing returns in terms of performance improvements.

\bibliographystyle{apsrev4-2-etal}
\bibliography{main}

\end{document}